\documentclass[aps, prl, preprint]{revtex4-2}
\usepackage{graphicx} 
\usepackage{amsmath}
\usepackage{amssymb}
\usepackage{orcidlink}
\usepackage{booktabs}

\newcommand{\prlsec}[1]{\textbf{\textit{#1 ---}}}
\newcommand{\prlsubsec}[1]{\textit{#1---}}

\begin{document}

\title{Gravitational-Wave Signatures of Cosmic Strings Falling into Black Holes}

\author{Ishan Swamy \orcidlink{0009-0003-7755-8010}}

\author{Deobrat Singh \orcidlink{0000-0003-0425-3243}}
\email{deobrat.singh@mitwpu.edu.in}
\thanks{Corresponding Author}
\affiliation{Department of Physics, Dr. Vishwanath Karad MIT World Peace University, Pune, India}

\date{\today}

\begin{abstract}
    Cosmic strings --- hypothetical one-dimensional topological defects formed in the early universe --- are yet to be observed, with multiple detection methods such as particle radiation, gravitational waves and lensing being proposed. Here we present a novel framework to search for cosmic strings by modelling them as perturbations within non-rotating black hole spacetime, focusing on their imprint on the resulting gravitational wave emission. We demonstrate that strings falling into stellar mass black holes can produce signals within the sensitivity range of current detectors, with signal-to-noise ratio exceeding 8 for certain representative black holes. For motion confined to the equatorial plane, we find that the cross polarization vanishes, while the plus polarization carries a characteristic dependence on the string tension and the black hole mass and distance. Our results establish black hole-cosmic string interactions as a potential new channel for probing cosmic strings through gravitational-wave observations.
\end{abstract}

\maketitle

\prlsec{Introduction}
Gravitational Wave (GW) observations, aren't restricted to binary black holes, with recent studies suggesting analysing and detecting objects such as cosmic strings \cite{Buch21, Chang22, Josu24, Chitose25, Wang25} ---  topological defects predicted to emit gravitational radiation as they evolve and interact\cite{kibble76, Vachaspati85, caldwell92, damour00, siemens07, Matsunami19, Baeza24}. While cosmic strings have yet to be conclusively observed, their gravitational wave signatures have attracted significant theoretical and observational interest, with ongoing efforts to constrain their properties using data from LIGO-Virgo-KAGRA \cite{Aasi14, Auclair20, Abbott21} and NANOGrav observations \cite{Hindmarsh23, Kume24}. \\

Detection of cosmic string would not only confirm predictions of certain cosmological models, but will also open an avenue into probing new physics. Stochastic gravitational waves from cosmic string networks, in particular can carry key information regarding early universe processes such as phase transition\cite{Sousa24} and potentially connect physics beyond the standard model with quantum gravity \cite{Eichhorn24}. Cosmic strings have also been associated with particle radiation \cite{Davis86, Vilenkin86, Vilenkin87, Saurabh20} and large-scale structure formation \cite{Turok84,  Silk1984, Vachaspati1991, Shlaer2012, Jiao23, Jiao2024}. Particularly, cosmic strings are theorised to act as seeds for intermediate black holes \cite{Brand21}. Furthermore, the coexistence of primordial black holes (PBHs) and cosmic strings may give rise to interconnected networks whose evolution can trigger PBH mergers \cite{Vilenkin18}. The interaction of cosmic strings with black holes has therefore attracted considerable interest\cite{Aryal86, Larsen93, larsen94, Larsen96, larsen99, Frolov99, Dubath07, CHEN08, Kinoshita16, Xing21, ahmed24}, with the authors also having studied this interaction previously in X-ray binary systems \cite{Swamy25, singh25, Swamyprd}. \\

Motivated by the rich phenomenology of black hole - cosmic string interactions, and their potential implications for gravitational-wave astronomy, we investigate the dynamics of a circular cosmic string in a Schwarzschild spacetime. Treating the string as a perturbation of the Schwarzschild background, we calculate the resulting outgoing gravitational-wave signal, thereby exploring the possibility of using gravitational-wave observations as a probe of cosmic strings and their interactions with black holes. We find that for black holes with certain mass and distance, the infall of the cosmic string towards the black hole lies in the detectable range of current GW detectors with Signal-to-Noise ratio as high as 38 possible. For the equatorial plane motion considered it is shown that the cross polarization vanishes and the plus polarization is dependent on the string tension along with the mass and distance of the black hole. Throughout the letter we work in geometric units $G=c=1$ unless specified otherwise.\\

\prlsec{Circular String induced in Schwarzschild spacetime}
We consider a Nambu-Goto string with a string tension $\mu$ given by the action
	\begin{equation}
			S_{\mathrm{NG}} = -\mu\int \mathrm{d}\tau \mathrm{d}\sigma \sqrt{-\mathrm{det}[G_{ab}]}
	\end{equation}	
where $\tau, \sigma$ are the worldsheet coordinates. Here, $G_{ab} = g_{\mu\nu}X^\mu_{,a}X^\nu_{,b}$ is the induced metric on the worldsheet with (a,b) as the worldsheet indices and $(\mu, \nu)$ as the spacetime indices.

For a circular string we make the ansatz \cite{larsen94, larsen99},
	\begin{equation}
			t = t(\tau), \quad r = r(\tau), \quad \theta = \theta(\tau), \quad \phi = \sigma		
            \label{eq:ansatz}
	\end{equation}

\begin{figure}[ht]
    \centering
    \includegraphics[scale = 0.25]{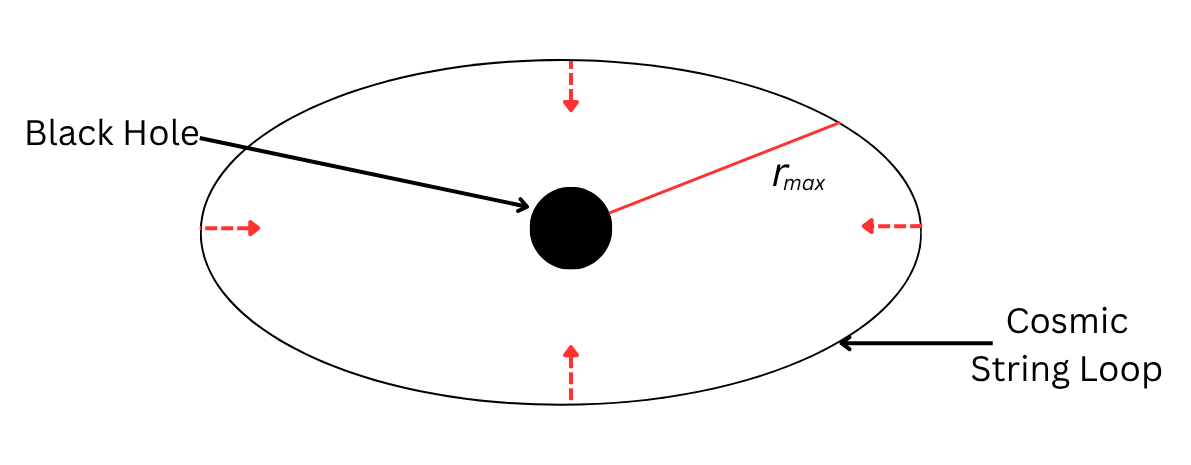}
    \caption{Schematic depiction of the considered cosmic string black hole system.}
    \label{fig:illust}
\end{figure}

The stress-energy tensor for a cosmic string is defined as \cite{vilenkin94}
\begin{widetext}
	\begin{equation}
		T^{\mu\nu} = -\frac{\mu}{\sqrt{-g}}\int \mathrm{d} \tau \mathrm{d}\sigma\sqrt{-G}G^{ab}X^\mu_{,a}X^\nu_{,b}\delta^{(4)}(x-X(\sigma, \tau))
        \label{eq:seten}
	\end{equation}
which for the ansatz (Eq.~\ref{eq:ansatz}) gives
    \begin{equation}
    	T^{\mu\nu}(t, r, \theta) = -\frac{\mu}{\sqrt{-g}}\frac{\sqrt{-G}G^{ab}X^\mu_{,a}X^\nu_{,b}}{|\dot{t}|} \delta(r - r_{\rm cs}(t))\delta(\theta - \theta_{\rm cs}(t))
    \label{eq:spseten}
    \end{equation}
\end{widetext}

Embedding our circular string in schwarzschild spacetime with $f = 1-\frac{2M}{r}$
	\begin{equation}
		ds^2 = -fdt^2 + f^{-1}dr^2 + r^2d\Omega^2
	\label{eq:sch_met}
	\end{equation}
gives, 
	\begin{equation}
	X^\mu_{,\tau} = (\dot{t}, \dot{r}, \dot{\theta}, 0) ;\quad	X^\mu_{,\sigma} = (0, 0, 0, 1)
    \label{eq:X}
	\end{equation}
    and
	\begin{equation}
	G_{ab} = 
		\begin{pmatrix}
			-f\dot{t}^2+\frac{\dot{r}^2}{f} + r^2\dot{\theta}^2 & 0\\ 
			0 & r^2 \sin^2{\theta}
		\end{pmatrix}
	\label{eq:indmet}
	\end{equation}

where the $\dot{t}$, $\dot{r}$ and $\dot{\theta}$ are with respect to $\tau$.
For a string in the equatorial plane, $\theta = \pi/2 \Rightarrow \dot{\theta} = 0$. The equations of motion become \cite{Frolov99}, 
\begin{equation}
	\dot{r}^2 + fr^2 = E^2 ; \quad \dot{t} = E/f
	\label{eq:mot}
\end{equation}

Finally, using Eq.~\ref{eq:X}, Eq.~\ref{eq:indmet} and Eq.~\ref{eq:mot} in Eq.~\ref{eq:spseten}, we get,
 \begin{widetext}
     \begin{equation}
    T_{\mu\nu} = \begin{pmatrix}
    		\mu Ef/r^2 &  -\mu\dot{r}/r^2 & 0 & 0\\
    		-\mu\dot{r}/r^2 & \mu\dot{r}^2/Er^2f & 0 & 0 \\
    		0 & 0 & 0 & 0 \\
    		0 & 0 & 0 & -\mu r^2f/E
    	\end{pmatrix} \delta[r - r_{\rm cs}(t)]\delta[\theta-\pi/2]
    \label{eq:seten1}
    \end{equation} 
 \end{widetext}

\prlsec{Gravitational perturbations}
To model the perturbing circular cosmic string on a Schwarzschild background, we adopt the gauge-invariant metric perturbation formalism of Martel and Poisson~\cite{martel04}.

\prlsubsec{Even Parity}
The source terms for even parity following Eq.~\ref{eq:seten1} are
	    \begin{equation}
			Q^{ab}_{\ell0} = 16\pi^2 T^{ab}_{coeff} Y^{\ell0}(\pi/2)\delta_r
		\end{equation}
with the convention $a,b \equiv t, r$ and $A,B \equiv \theta, \phi$. This gives
		\begin{align}
			Q^{tt}_{\ell0} &= \frac{16\pi^2\mu E}{fr^2}Y^{\ell0}\delta_r \\
			Q^{tr}_{\ell0} &= \frac{16\pi^2\mu\dot{r}}{r^2}Y^{\ell0}\delta_r\\
			Q^{rr}_{\ell0} &= \frac{16\pi^2f\dot{r}^2}{Er^2}Y^{\ell0}\delta_r
		\end{align}
		Next, 
		\begin{equation}
			Q^a_{\ell0} = \frac{16\pi r^2}{\ell(\ell+1)}\int{T^{aB}Y^{\ell0}_B\rm{d}\sigma} = 0
		\end{equation}
		Finally,
		\begin{align}
			Q^\flat_{\ell0} = \frac{-16\pi^2\mu f}{E}Y^{\ell0}\delta_r 
		\end{align}
		and
		\begin{align}
			Q^\sharp_{\ell0} = \frac{-32\pi^2r^2\mu f}{E(\ell-1)(\ell+2)}Y^{\ell0}\delta_r
		\end{align}
		where,
		\begin{equation}
			Y^{\ell0}_{AB} = (D_A D_B + \frac{1}{2}\ell(\ell+1)\sigma_{AB})Y^{\ell0} \nonumber
		\end{equation}

		These terms act as the source of the Zerilli equation given by \cite{martel04}
		\begin{equation}
			(\Box - V_{even})\Psi_{even} = S_{even}
		\end{equation}
		where the potential 
        \begin{widetext}
           \begin{equation}
			V_{\rm even} = \frac{1}{\Lambda^2}\left[\gamma^2\left(\frac{\gamma+2}{				     r^2} 
			         + \frac{6M}{r^3}\right) +\frac{36M^2}{r^4}\left(\gamma+ 					\frac{2M}{r}\right)\right]
		\end{equation}
        where $S_{\rm even}$ is
		\begin{align} 
			S_{\rm even} =& \frac{4}{\Lambda} Q^r - \frac{1}{r} Q^\sharp + \frac{2}{(\mu+2)\Lambda} \biggl\{2r^2 f \frac{\partial}{\partial r}\biggl( f Q^{tt} - \frac{1}{f} Q^{rr} \biggr) \nonumber \\ 
			     &+ \frac{24M}{\Lambda} Q^{rr} + 2r f Q^\flat \nonumber \\ 
		   	     &- \frac{r}{\Lambda}\biggl[ \gamma(\gamma-2) + 12(\gamma-3) \frac{M}{r} + 84\frac{M^2}{r^2} \biggr]\biggl( f Q^{tt} - \frac{1}{f} Q^{rr} \biggr) \biggr\}. 
		\end{align} 
        \end{widetext}
		
		Here, 
		\begin{equation}
			\gamma = (\ell-1)(\ell+2); \quad \Lambda = \gamma + \frac{6M}{r}
		\end{equation}
		Using Eq.(18-21, 23, 25) in Eq. (28),
		\begin{equation}
			S_{\rm even} = A_\ell \delta_r + B_\ell \delta'_r
            \label{eq:source_even}
		\end{equation}
		where,
        \begin{widetext}
            \begin{align}
			A_\ell &= \frac{32\pi^2\mu}{E\Lambda}Y^{\ell0}\left\{\frac{\lambda}{\gamma}fr + \frac{1}{\gamma+2}\left[\frac{24Mf\dot{r}^2}{\Lambda r^2} - 6f^2r - \frac{rf}{\Lambda}D\right]\right\}\\
			D &= \gamma(\gamma-2) + 12(\gamma-3)\frac{M}{r} + 84\frac{M^2}{r^2} \nonumber \\
			\text{and}& \nonumber\\
			B_\ell &= \left(\frac{32\pi^2\mu}{E\Lambda}\right)\left(\frac{2r^2f^2}{\gamma+2}\right)Y^{\ell0}
		\end{align}
        \end{widetext}

\prlsubsec{Odd Parity}
Similar to the even parity equations, the odd parity source term \cite{martel04} reduces to,
\begin{equation}
	P^a = \frac{16\pi r^2}{l(l+1)}\int{T^{aB}\bar{X}^{l0}_B} \rm{d}\omega = 0 
\end{equation}

where $\bar{X}^{lm}_B$ is the odd parity harmonics. This leads to 
\begin{equation}
	S_{\rm odd} = -\frac{l(l+1)}{r^2} \epsilon^{ab}\nabla_a P_b = 0
\end{equation}
and hence,
\begin{equation}
		(\Box - V_{\rm odd})\Psi_{\rm odd} = 0	
\end{equation}
with potential
\begin{equation}
	V_{\rm odd} = \frac{l(l+1)}{r^2} - \frac{6M}{r^3}
\end{equation}

\prlsubsec{Gravitational Wave}
At future null infinity, the two GW polarizations \cite{martel04} (for $m = 0$) correspond to
\begin{equation}
	h_+ = \frac{1}{r}\sum_{l0}\Psi^{l0}_{\rm even}\left[\frac{\partial^2}{\partial\theta^2} + \frac{1}{2}l(l+1)\right]Y^{l0}
	\label{eq:h_plus}
\end{equation}
and 
\begin{equation}
	h_\times = \frac{1}{r}\sum_{l0}\Psi^{l0}_{\rm odd}\left[\frac{\partial^2}{\partial\theta^2} + \frac{1}{2}l(l+1)\right]Y^{l0}
\end{equation}
where $\Psi^{l0} \equiv \Psi^{l0}(u, r=\infty)$.

\prlsec{Results and Discussions}
We start by choosing the string tension $\mu$, setting it to $10^{-6}$, inspired by GUT models \cite{Chase86,Croon19}. We set the string energy parameter to $E=5M$, placing the string initially at a sufficiently large distance from the black hole. As mentioned earlier, we use geometric units where $G=c=1$ and also set $M=1$.\\

The even parity Zerilli equation is solved numerically for $\Psi$ using a finite-difference method for modes $\ell = 2, 4, 6, 8$, with initial value $\Psi_{\rm even}^{l0} = 0$. In Eq.~\ref{eq:source_even}, the delta function $\delta_r$ is approximated by a narrow Gaussian of width $\sigma = 6~\mathrm{d}r_*$, where $dr_*$ denotes the radial step size in the solver (in tortoise coordinate $r_* = r + 2M\ln\left|\frac{r}{2M} - 1 \right|$).

\begin{figure}
    \centering
    \includegraphics[scale = 0.24]{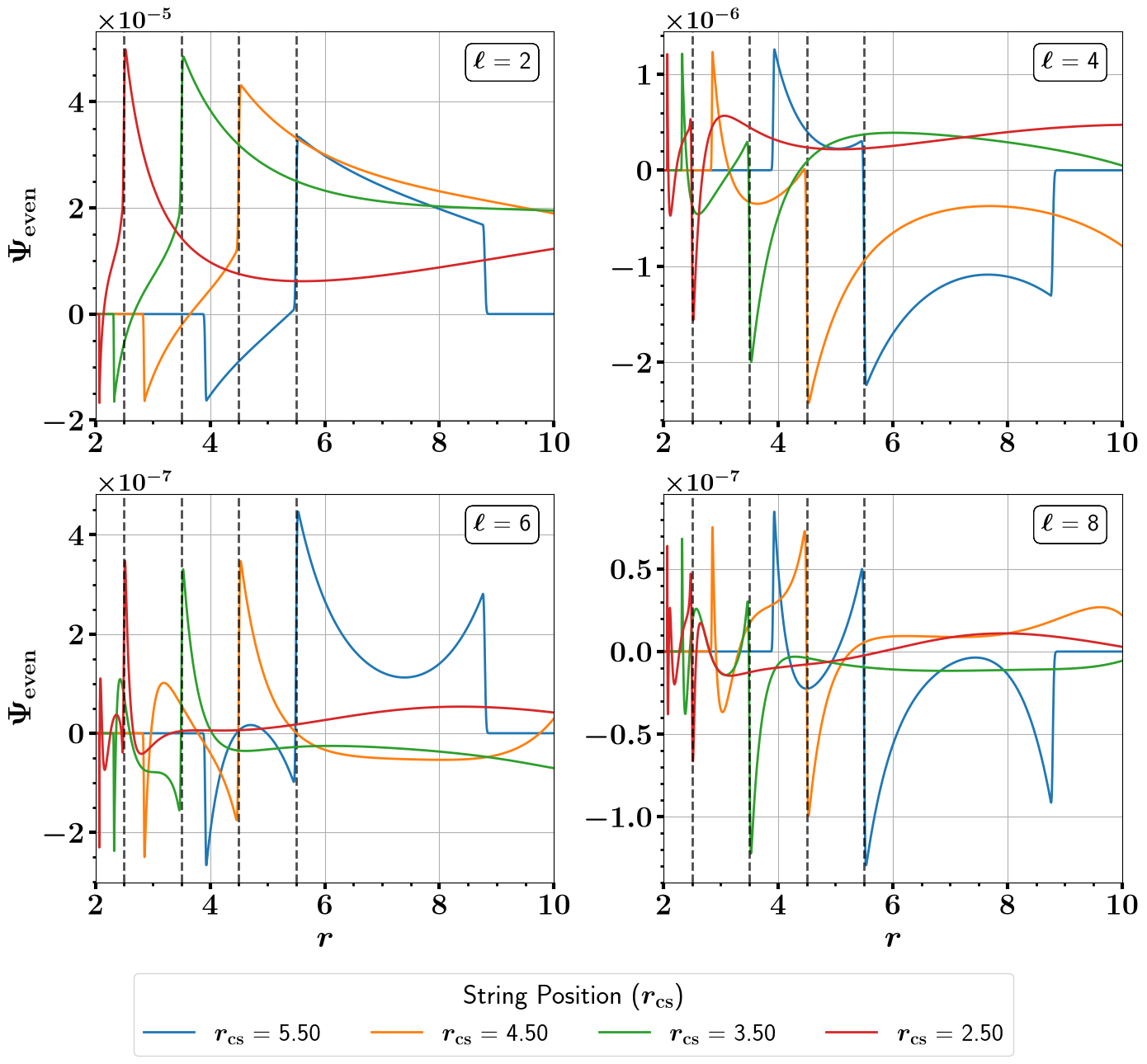}
    \caption{Solution of the even parity Zerilli equation for l = 2, 4, 6, 8. The different colours correspond to snapshots of the waveform when the string is at positions $r_{\mathrm{cs}} = 2.5M$, $3.5M$, $4.5M$, and $5.5M$ marked by the black dashed lines.}
    \label{fig:zerilli}
\end{figure}

Fig.~\ref{fig:zerilli} presents the solution of the Zerilli equation for the four even modes considered, with the string located at $2.5M$, $3.5M$, $4.5M$, and $5.5M$ as indicated by the grey dotted line. The corresponding Zerilli waveforms are represented by the colours red, green, orange and blue, respectively. As is visible, there is a sharp discontinuity at these four positions, arising from the delta function $\delta_r$ in Eq.~\ref{eq:source_even}. To the right of each discontinuity is the wave propagating outwards towards infinity, while the wave on the left propagates toward the horizon. The outward-propagating wave is stretched by the black hole's gravitational field. Among the modes, $\ell = 2$ is dominant; the higher-mode peaks are lower by one or two orders of magnitude.

For the odd mode, choosing the initial value $\Psi_{\rm odd}^{l0} = 0$ yields a trivial solution and consequently $h_\times = 0$, i.e., the absence of cross-polarisation. The lack of cross-polarisation can be attributed to restricting the motion to the equatorial plane, thus providing a crucial indicator of radial-only motion and spherical symmetry of the system. \\

\begin{figure}
    \centering
    \includegraphics[scale = 0.35]{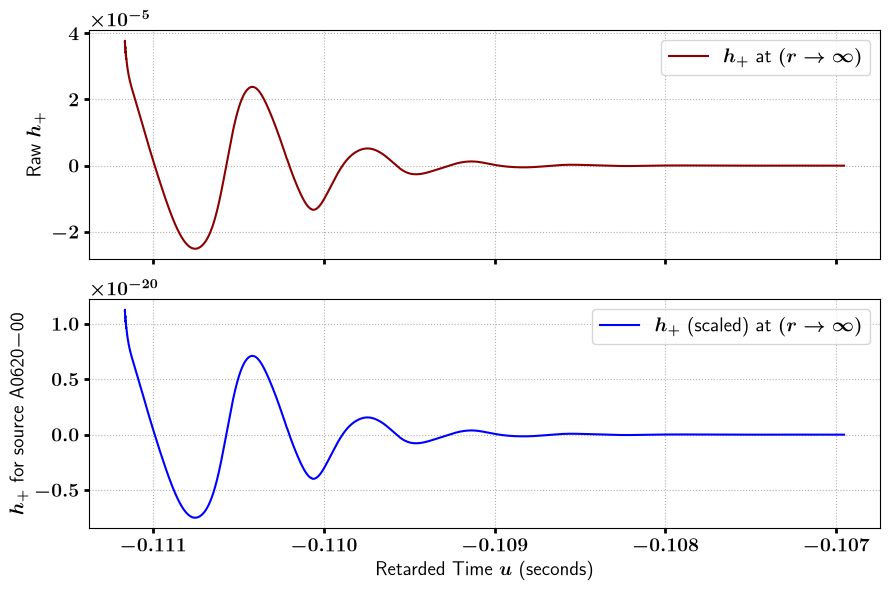}
    \caption{$h_+$ strain estimated at future null infinity (top). Rescaled $h_+$ strain for a source black hole A0620-00.}
    \label{fig:h+_strain}
\end{figure}

The plus polarisation ($h_+$) remains non-zero and is plotted in Fig.~\ref{fig:h+_strain} as a function of retarded time $u = t - r_*$ measured in seconds. The top panel presents the raw $h_+$ strain obtained in geometric units with $M = 1$, displaying the ringdown signal with a decaying tail produced as the cosmic string loop falls into the black hole. The bottom panel of Fig~\ref{fig:h+_strain} shows the strain converted to SI units for an example source, A0620-00, whose black hole has mass $M = 6.61 M_\odot$ and lies 1.06~kpc away, with a peak amplitude of $\mathcal{O}(10^{-20})$. \\

\begin{figure}
    \centering
    \includegraphics[scale=0.35]{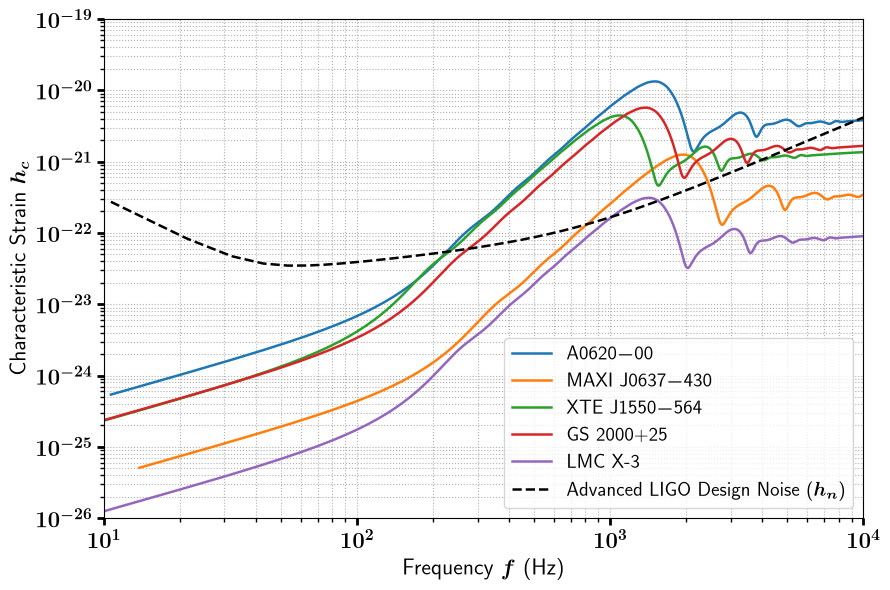}
    \caption{Characteristic Strain $h_c$ versus frequency for 5 source black hole systems. The black dotted line corresponds to the current lower limit of GW detection -- the Advanced LIGO Design Noise.}
    \label{fig:h_c_freq}
\end{figure}

To determine whether this signal is within the limits of current GW detectors, we move to the frequency domain and evaluate the characteristic strain $h_c(f) = 2f|\tilde{h}(f)|$ where $\tilde{h}_{+}(f) =\int_{-\infty}^{+\infty}h_{+}(t)\,e^{-2\pi i f t}\, \mathrm{d}t$. We compute $h_c(f)$ for five representative black holes in the stellar-mass range (their properties stated in Table \ref{tab:snr}) and plot it in Fig.~\ref{fig:h_c_freq}. Three systems, namely A0620-00(blue), XTE J1550-564 (green) and GS 2000+25 (red), lie noticeably above the black dotted line, which marks the lower sensitivity limit of current GW detectors (Advanced LIGO Design Noise), plotted using the pycbc package \cite{pycbc}. Furthermore, the Signal-to-Noise ratio (SNR) for these three sources is sufficiently above the minimum single detector threshold ($\rho_{min} \simeq 8$) \cite{abbott18} for detection strongly suggesting that a cosmic string loop falling into a black hole can be potentially detected by current GW detectors. 

\begin{table*}[htbp]
\caption{\label{tab:snr}Example Black Holes with their Mass ($M_\odot$) and Distance (kpc) in the second and third columns, and their references in column 5. Column 4 lists our computed corresponding Signal-to-Noise ratio in the range $10-10^4$~Hz.}
\begin{ruledtabular}
\begin{tabular}{lcccc}
Black Hole & Mass ($M_\odot$) & Distance (kpc) & SNR ($10-10^4$~Hz) & Reference \\
\colrule
A0620-00 & 6.61 & 1.06 & 38.79 & \cite{Cantrell10}\\
MAXI J0637-430 & 5.10 & 8.7 & 2.64 & \cite{Soria22}\\
XTE J1550-564 & 9.10 & 4.38 & 18.56 & \cite{Orosz11}\\
GS 2000+25 & 7.20 & 2.7 & 18.39 & \cite{Ioannou04, Corral-Santana16}\\
LMC X-3 & 6.98 & 48.1 & 0.96 & \cite{Orosz09, Orosz14}\\
\end{tabular}
\end{ruledtabular}
\end{table*}

\begin{figure}
	\centering
	\includegraphics[scale = 0.4]{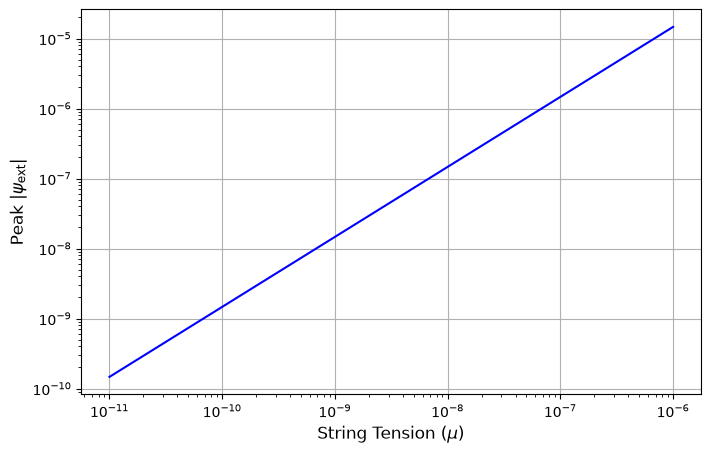}
	\caption{String Tension $\mu$ vs Peak value of $\Psi_{\mathrm{even}}$}
	\label{fig:psi_vs_mu}
\end{figure}

Furthermore, $|\Psi_{\mathrm{even}}|$ and consequently the strain $h_+(u)$ are linearly related to the cosmic string tension $\mu$ as shown in Fig.~\ref{fig:psi_vs_mu} and as expected from Eq.~\ref{eq:h_plus}. Based on this relation, we establish the following equation

\begin{align}
	&|\Psi| \propto h_+ \propto 10\mu \nonumber \\
	\Rrightarrow\quad &h_+(\mathrm{scaled}) \propto 10^4 \mu \frac{M(M_\odot)}{D_s(\mathrm{meters})}
	\label{eq:h_mu_rel}
\end{align}
where $M$ is the mass of the black hole in $M_\odot$ and $D_s$ is its distance from the observer in meters. Further, from Fig.~\ref{fig:h_c_freq} it is visible that, $h_n(f) \sim 10^{-22}$ around peak $h_c(f)$, and so it can be loosely said that for a signal to be detectable,
\begin{equation}
	(h_c)_{\mathrm{peak}} \propto \frac{\mu M}{D_s} \gtrsim 10^{-22}
	\label{eq:hc_limit}
\end{equation}
It is crucial to note that satisfying this relation does not guarantee detection, but for a range of allowed $\mu$ values, this relation can atleast rule out black holes that do not satisfy it.

Thus, Eq.~\ref{eq:h_mu_rel} and Eq.~\ref{eq:hc_limit} shows that the amplitude of the GW signal, and therefore its detectability, depends on the source’s mass and distance as well as the tension of the perturbing cosmic string. Moreover, if such an event is observed, inverting the relation provides an estimate of the perturbing string’s tension.\\
\\

\prlsec{Conclusions}
This study examines a Nambu–Goto circular cosmic string falling toward a non-rotating black hole and perturbing the background spacetime. The stress-energy tensor for such a case has been derived, and the Zerilli equation is solved, giving the gravitational wave signal for this system. For the ansatz considered, the cross-polarisation $h_\times$ vanishes, while the plus-polarisation $h_+$ depends on the cosmic string tension and on the black hole’s mass and distance from the observer (GW detector). Further, analysis of the strain for 5 example black holes revealed that for certain black hole sources, the signal exceeds the Advanced LIGO Design Noise. This suggests that these events can generate signals that are not only detectable but also loud, making them excellent probes for cosmic string detection. \\

There are, however, important caveats. This work addresses a highly specific string orientation, while realistic scenarios must also take motion in the angular planes into account. Assuming a non-rotating black hole is idealistic, and confines the framework to stellar black holes, which are expected to have a lower likelihood of loop capture over their lifetimes \cite{Xing21}. This further underscores the significance of our work: it provides a framework for identifying such a rare event, ensuring that a genuine detection is not overlooked for lack of templates.

Supermassive black holes (SMBHs) are of particular interest, as they are predicted to capture at least one loop \cite{Xing21} in their lifetime and will be explored by the authors in the future. Bosonic Strings and superconducting strings are likewise fascinating, raising new challenges and potential probes through particle emission, gravitational backreaction and loop decay. This novel study serves as an initial inquiry in the direction of detecting cosmic strings through their gravitational interaction with black holes. Advances in gravitational-wave technology, together with a forthcoming third generation observatories capable of achieving significantly greater sensitivity, offer promising prospects for probing the gravitational-wave signatures of cosmic strings.

\section*{Acknowledgements}
The authors would like to thank Anupreeta More, Jagdish Naik, Maxim Khlopov, and Maxim Krasnov for useful discussions and valuable comments.

\bibliographystyle{apsrev4-2}
\bibliography{citations}

\end{document}